\documentclass[sigconf,nonacm]{acmart}
\usepackage{threeparttable}
\usepackage{amsmath,amsthm}
\newtheorem{theorem}{Theorem}
\newtheorem{proposition}[theorem]{Proposition}
\begin{document}
\title{Optimal Auditing with Shared-Evidence in Static and Strategic Settings}
\author{Hsun-Wei Chou}
\author{Hao-Tsung Yang}
\begin{abstract}
We study budget-constrained auditing with shared evidence, where one document may involve several agents and each agent may appear in several documents. For behavior that has already occurred, we consider counting detected incidences and counting distinct agents, and apply established optimization methods under equal and unequal audit costs. When agents observe the audit policy before acting, we instead minimize the largest individual best-response payoff. With additive payoffs, these values depend only on document audit probabilities. Under equal audit costs, a compact linear program computes optimal probabilities, and dependent rounding implements them within budget in every draw. For unequal audit costs, an exact LP over feasible schedules remains available but may require exponentially many variables. We then examine when uniform sampling is optimal. Opportunity and sharing counts alone cannot determine this: different connections can yield different optimal values even when those counts remain fixed. Under equal audit costs normalized to one, with every gain and payoff reduction set to one, we give a necessary and sufficient condition for uniform optimality, allowing unequal opportunity counts. If the condition fails, nonuniform probabilities strictly improve the outcome at every interior integer budget. Synthetic experiments illustrate the benefits of optimized mixed policies and check their execution. Further tests show agreement between the uniform-optimality condition and direct optimization.
\end{abstract}
\maketitle
\hypersetup{pdfauthor={Hsun-Wei Chou, Hao-Tsung Yang}}
\section{Introduction}\label{sec:introduction}
Auditing helps organizations detect violations, enforce rules, and verify the truthfulness of submitted information. When review resources are limited, it is essential to deploy them effectively so that they cover a wide range of potential violations. This problem has become more severe in recent years with the popularity of generative AI and large language models (LLMs). For example, the number of applications submitted on LinkedIn increased by 45\% from 2024 to 2025~\cite{kessler2025employers}. In academia, conferences and journals across many fields have also received substantially more submissions in recent years~\cite{hanson2024strain,gartenberg2026more}, overwhelming the peer-review system.

Research on audit allocation accounts for both the cost of inspection and the behavior of potential violators. Audit games optimize inspection probabilities and punishment~\cite{blocki2013audit}, with extensions for multiple audit resources~\cite{blocki2015multiple} and related inspection models for imperfect detection~\cite{boone2025inspection}. These strategic allocation problems build on Stackelberg games~\cite{von1953theory}. A defender first commits to a policy, and an adversary chooses its actions after observing that policy. Research provides methods for optimal pure and mixed commitment~\cite{conitzer2006commit}, uncertain attacker types~\cite{paruchuri2008bayesian}, and large randomized allocations~\cite{kiekintveld2009massive}. This framework supports deployed security applications~\cite{tambe2011security,sinha2018survey}. Extensions also allow multiple attack opportunities and non-additive utilities~\cite{korzhyk2011multiple,wang2017nonadditive,yang2026patrol}. Thus audit allocation can shape behavior as well as determine which violations are detected.

In this work, we focus on a feature of the review unit itself: the review unit and the agents are connected in such a way that one audit can examine evidence involving several agents. For example, in patient-record auditing, where auditors investigate records for the risk of unauthorized employee access~\cite{rdash2025audit,hhs2011ucla}, reviewing one patient's access history brings several employees' actions under scrutiny. In resume screening, verifying a competition that many applicants report attending can likewise be more valuable than verifying one listed by only a few. In financial auditing, several companies are connected when they share the same resource, such as a buyer, supplier, or employee, and auditing this shared resource can detect fraud more efficiently~\cite{cff2014art69b,vanvlasselaer2017gotcha}. To formalize these connections, we call an evidence unit reviewed in one audit a \emph{document}. Several agents may share a document, and each agent may appear in other documents. Choosing documents therefore determines which combinations of agents are inspected. We consider shared evidence both when behavior is fixed and when agents observe the audit policy before acting. In the strategic cases, increasing one document's audit probability affects several agents, each of whom may retain opportunities elsewhere.

Related research already considers shared defensive effects. Protection externalities let a resource protect multiple targets~\cite{gan2015externalities}. Network security models combine resource sharing with different defending requirements~\cite{bai2022mixed,bai2025mixed}. Inspection games also allow detectors to monitor overlapping sets of components~\cite{bahamondes2025inspection}. Our question is how these shared effects interact with the way each agent's opportunities are added up: auditing one document reduces the gains of every agent it involves, but each agent's payoff is the total over all of its documents. It is not clear what would be the optimal audit strategy to lower the payoff among all the agents.

\textit{Our contributions.} We connect static detection and strategic auditing through the same shared-evidence graph. For static detection, we distinguish counting incidences from counting distinct agents. The resulting objectives map to established selection, knapsack, and coverage methods~\cite{schrijver2003combinatorial,nemhauser1978,khuller1999coverage,sviridenko2004}. For strategic agents, we derive best-response values and, under equal audit costs, formulate a compact LP over document audit probabilities. We then apply existing dependent rounding~\cite{gandhi2006} to implement an optimal policy that respects the budget in every draw. For unequal audit costs, we give an exact LP over feasible schedules, which may require exponentially many variables. In order to understand the structure of the optimum, we characterize when uniform sampling already attains the optimum. Under equal audit costs, with every gain and payoff reduction set to one, we give a necessary and sufficient condition that allows agents to have different opportunity counts. Its proof uses agent weights to balance the documents, linking the condition to fractional covering~\cite{chung1988fractional}, together with standard convex arguments~\cite{boyd2004convex,schrijver2003combinatorial}. If the condition fails, the proof constructs a feasible adjustment from uniform that strictly lowers the largest individual payoff at every interior integer budget. Appendix~\ref{app:connections} shows why opportunity and sharing counts alone cannot decide this. Lastly, we validate our theoretical analysis via synthetic experiments which compare strategic policies and check execution and uniform optimality against the theoretical results.

Table~\ref{tab:intro_results} summarizes the results and their assumptions.

\begin{table}[t]
\centering
\caption{Objectives, results, and scope. Entries give the optimality guarantee.}
\label{tab:intro_results}
\small
\begin{threeparttable}
\begin{tabular}{@{}lcc@{}}
\toprule
& \multicolumn{2}{c}{Audit cost}\\
\cmidrule(l){2-3}
Setting & Equal & Unequal\\
\midrule
Static: detected incidences        & Exact & Exact (pseudo-poly.)\\
Static: distinct detected agents   & $1-1/e$ & $1-1/e$\\
Strategic: max.\ individual payoff & Exact & Exact (exp. constraints)\tnote{$\dagger$}\\
Strategic: uniform optimality      & Iff condition\tnote{$\ddagger$} & ---\\
\bottomrule
\end{tabular}
\begin{tablenotes}[flushleft]
\footnotesize
\item[$\ddagger$] With unit gains and payoff reductions; opportunity counts may differ.
\item[$\dagger$] The LP uses one variable for each feasible audit set and may therefore be exponentially large. The equal-cost dependent-rounding method does not directly apply.
\end{tablenotes}
\end{threeparttable}
\end{table}

\section{Static Auditing of Shared Evidence}\label{sec:static}

We first consider behavior that has already occurred, so audit selection changes what is detected but not agents' past actions. We represent the employees and access logs from the introduction as agents and documents, respectively, and define the two detection objectives on their connections.

Represent the shared evidence by a bipartite graph $G=(\mathcal A\cup\mathcal D,\mathcal E)$, where $\mathcal A$ is the set of agents and $\mathcal D$ is the set of documents, with $n=|\mathcal D|$. A document is an evidence unit reviewed in a single audit, rather than necessarily a single file. An edge $(a,d)\in\mathcal E$, called an incidence, links agent $a$ to a document containing that agent's activity. Let
\[
\begin{aligned}
\delta(a)&=\{d:(a,d)\in\mathcal E\},\\
N(d)&=\{a:(a,d)\in\mathcal E\}.
\end{aligned}
\]
Thus $\delta(a)$ lists the documents involving agent $a$, and $N(d)$ lists the agents involved in document $d$. Auditing a document examines all its incidences. In addition, there is a cost $c_d>0$ for every auditing document $d$. Let $B\geq0$ be the available budget and the auditor selects a set $S\subseteq\mathcal D$ satisfying
\begin{equation}\label{eq:budget}
\sum_{d\in S}c_d\leq B.
\end{equation}
With equal audit costs, set $c_d=1$ for all $d$ and take $B$ to be a nonnegative integer. With unequal costs, $c_d>0$ and $B\geq0$ need not be integers.

By paying the cost $c_d$ for a document $d$, we count the incidence $(a,d)$ as detected if it reveals a violation involving that agent $a, a\in N(d) $. Whether the audit reveals a violation is described by the detection probabilities introduced in the following subsections. %

There are two detection objectives. The auditor may value each detected incidence separately, including several involving the same agent, or may count each detected agent only once. Section~\ref{sec:inc} studies incidence detection, and Section~\ref{sec:agent} studies distinct-agent detection, both initially with equal audit costs. Section~\ref{sec:cost} then considers unequal audit costs on both objectives.

\subsection{Counting detected incidences}\label{sec:inc}
For each incidence $(a,d)$, let $p_{ad}\in[0,1]$ be the probability that auditing $d$ reveals a violation at that incidence, and let $w_{ad}\geq0$ be the value of detecting it. These are known inputs that do not change with the selected audit set. Unit weights count the expected number of detected incidences; unequal weights allow some detections to carry more value.

Each incidence in document $d$ contributes expected value $p_{ad}w_{ad}$. Define $W_d$ as the total expected detection value of auditing that document, and $H_{\mathrm{inc}}(S)$ as the corresponding value of an audit set $S$. Because different incidences count separately, including those involving the same agent,
\begin{equation}
W_d=\sum_{a\in N(d)}p_{ad}w_{ad},\qquad
H_{\mathrm{inc}}(S)=\sum_{d\in S}W_d.
\end{equation}
Linearity of expectation suffices for these expressions; detection events need not be independent.

\begin{proposition}
\label{prop:opt_equalcost_incid}
    Under equal audit costs, selecting documents greedily in decreasing order of $W_d$ is optimal.
\end{proposition}

Proposition~\ref{prop:opt_equalcost_incid} states that an optimal set consists of the $\min\{B,n\}$ documents with largest scores $W_d$. To see why, suppose a selected document has a lower score than an omitted document. Exchanging them preserves feasibility and increases the objective. Repeating such exchanges yields this selection. This greedy rule is exact because each document has a fixed value, independent of the other selections, and all documents have the same cost.

\subsection{Counting each detected agent once}\label{sec:agent}
A fixed document score is no longer sufficient when repeated detections of the same agent count only once. If the selected documents already make an agent likely to be detected, another document involving that agent contributes less additional value. The relevant quantity is now the probability of detecting each agent at least once.

Let $u_a\geq0$ be the value of detecting agent $a$; unit weights count distinct detected agents in expectation. Unlike incidence detection, this objective requires the probability that all selected documents involving that agent fail to reveal an agent's violation. We assume independent incidence-level detection events for a fixed audit set, so this probability is the product of the individual failure probabilities:
\[
\prod_{d\in S\cap\delta(a)}(1-p_{ad}).
\]
Subtracting from one gives the probability of at least one detection. The expected total value of distinct detected agents is therefore
\begin{equation}
\label{eq:detect-agent}
H_{\mathrm{agent}}(S)=\sum_{a\in\mathcal A}u_a
\left[1-\prod_{d\in S\cap\delta(a)}(1-p_{ad})\right].
\end{equation}
If no selected document involves $a$, its detection probability is zero, as obtained by defining the empty product to be one.

We next establish two properties of Equation~\ref{eq:detect-agent} that justify the greedy approximation guarantee. Auditing an additional document cannot reduce the expected detection value; this is monotonicity. Moreover, once more documents have been added to the current set, adding a particular remaining document cannot yield a greater additional value; this diminishing-returns property is submodularity.
\begin{proposition}[Distinct-agent detection is monotone and submodular]\label{prop:submodular}
Under independent incidence-level detections, nonnegative agent weights, and detection probabilities in $[0,1]$, $H_{\mathrm{agent}}$ is nonnegative, monotone, and submodular, with $H_{\mathrm{agent}}(\varnothing)=0$.
\end{proposition}
\begin{proof}
Nonnegativity and the empty-set value follow directly from the definition. For $d\notin S$, only agents involved in $d$ can gain an additional chance of detection. For each such agent, adding $d$ contributes only when all documents in $S$ involving that agent fail to detect a violation and $d$ reveals one. Under the independence assumption, the probability of this event is $p_{ad}$ times the probability of no detection through $S$. Multiplying by the agent's value and summing gives
\[
\Delta(d\mid S)=\sum_{a\in N(d)}u_a p_{ad}
\prod_{e\in S\cap\delta(a)}(1-p_{ae}).
\]
Each term is the expected additional value from detecting an agent through $d$ who escaped detection through $S$. Every term is nonnegative, proving monotonicity. For $S\subseteq T$ and $d\notin T$, the product for $T$ contains all factors in the product for $S$, together with additional factors between zero and one. Therefore,
\[
\prod_{e\in T\cap\delta(a)}(1-p_{ae})
\leq\prod_{e\in S\cap\delta(a)}(1-p_{ae}).
\]
Multiplying by $u_a p_{ad}\geq0$ and summing yields $\Delta(d\mid T)\leq\Delta(d\mid S)$, proving submodularity.
\end{proof}
Proposition~\ref{prop:submodular} establishes the conditions for the classical greedy guarantee: under equal audit costs, greedy attains at least $1-1/e\approx63.2\%$ of optimum~\cite{nemhauser1978}. Unlike the rule in Section~\ref{sec:inc}, this greedy method is not guaranteed to be exact. Even when all detection probabilities and agent weights equal one, selecting documents to detect as many distinct agents as possible contains maximum coverage and is NP-hard. Appendix~\ref{app:hardness} gives the reduction from maximum coverage.

\subsection{Unequal audit costs}\label{sec:cost}
Different documents may require different amounts of work. We now retain the graph and detection objectives but allow unequal costs in~\eqref{eq:budget}.

For incidence detection, the scores $W_d$ remain fixed. What fails is selecting the highest-scoring documents without considering how much budget they consume. The problem becomes
\[
\max_{S\subseteq\mathcal D}\ \sum_{d\in S}W_d
\quad\text{subject to}\quad\sum_{d\in S}c_d\leq B,
\]
which is 0--1 knapsack. Integer costs and budget admit an exact $O(nB)$ dynamic program. This running time is pseudopolynomial: it depends on the numerical budget $B$, not just its encoding length.

Sorting by value per cost is not exact, shown by the following example. With budget three and documents having $(c_d,W_d)=(2,3)$ and $(3,4)$, ratio greedy selects the first document and obtains three, whereas selecting the second obtains four. Unequal costs require comparing feasible combinations rather than relying on this document ranking.

For distinct-agent detection, each document is an item to be selected, its audit cost $c_d$ is the item cost, and the expected detection value $H_{\mathrm{agent}}(S)$ is the value of the selected set. This value is nonnegative, monotone, and submodular, as established above. The audit budget requires $\sum_{d\in S}c_d\leq B$, which is a knapsack constraint.

This formulation matches the problem addressed by Sviridenko's algorithm~\cite{sviridenko2004}: maximizing a nonnegative monotone submodular function under a knapsack constraint. We can therefore apply that algorithm to select documents, obtaining a $(1-1/e)$ approximation.

Lastly, the methods above select a fixed audit set. Can randomizing the selection improve either static objective? When behavior is fixed, the answer is no. A randomized policy's expected value is a weighted average of the values of its feasible audit sets, so it cannot exceed the value of the best feasible set. However, when agents learn the audit policy before acting, their choices can change with that policy. We next study these responses and how they affect the auditor's objective and choice of policy.

\section{Strategic Auditing of Shared Evidence}
The static objectives evaluate detections after behavior has occurred. If agents learn the audit policy before acting, however, a more effective policy can discourage violations and produce fewer detections. This motivates us to formulate the problem as a Stackelberg game structure.

We retain the graph from Section~\ref{sec:static}, but an incidence $(a,d)$ now represents an opportunity available to agent $a$ before acting, rather than a record of activity that has already occurred. Unless stated otherwise, audit costs are normalized to one and $B\in\{0,\ldots,n\}$ limits the number of documents in every audit. We derive best responses and define the auditor's objective in Section~\ref{sec:response}, formulate a compact LP in Section~\ref{sec:lp}, and construct executable schedules in Section~\ref{sec:rounding}.

\subsection{Strategic agents and the payoff}\label{sec:response}
The auditor announces a policy, agents choose their actions, and only then is the audit schedule drawn. Let $\mathcal F_B=\{S\subseteq\mathcal D:|S|\leq B\}$ be the feasible schedules. A policy is a distribution $q$ on $\mathcal F_B$, where $q(S)\geq0$ and $\sum_{S\in\mathcal F_B}q(S)=1$. Agents know this distribution but not the schedule that will be drawn.

The audit probability of document $d$ is the total probability of schedules containing it:
\[
\pi_d=\Pr_{S\sim q}(d\in S)=\sum_{S\in\mathcal F_B:d\in S}q(S).
\]
For example, with $B=2$, suppose schedules $\{A,B\}$, $\{A,C\}$, and $\{B,C\}$ have probabilities $0.5$, $0.3$, and $0.2$. Then $(\pi_A,\pi_B,\pi_C)=(0.8,0.7,0.5)$. The distribution $q$ describes complete schedules; $\pi_d$ describes the probability of auditing one document. Each realized schedule must still satisfy the budget.

For opportunity $(a,d)$, let $v_{ad}\geq0$ be the gain from manipulation relative to honest action, and $s_{ad}\geq0$ the expected payoff reduction conditional on auditing $d$. These are known inputs, with payoffs measured on a comparable scale across agents. Exploiting an opportunity yields gain $v_{ad}$ before the audit-related reduction. If its document is audited, the payoff is reduced by $s_{ad}$ in expectation. Since this happens with probability $\pi_d$, the expected gain is $v_{ad}-\pi_d s_{ad}$. Agents may exploit any subset of their opportunities and maximize expected payoff. Payoffs are additive across the selected opportunities. Agents neither collude nor directly affect one another's payoffs. If agent $a$ exploits $T_a\subseteq\delta(a)$, its expected payoff is
\begin{equation}
U_a(T_a;q)=\sum_{d\in T_a}(v_{ad}-s_{ad}\pi_d).
\end{equation}
Each opportunity can thus be considered separately. Write $r_{ad}(\pi)=v_{ad}-s_{ad}\pi_d$ for its residual gain. It is clear that the best strategy for an agent is to take every positive-gain opportunity and reject every negative-gain one. Writing $[x]_+=\max\{x,0\}$, the general expression is
\begin{equation}\label{eq:response_en}
\begin{aligned}
\phi_a(\pi)&=\max_{T_a\subseteq\delta(a)}U_a(T_a;q)\\
&=\sum_{d\in\delta(a)}[v_{ad}-s_{ad}\pi_d]_+.
\end{aligned}
\end{equation}
We need not enumerate action subsets. Each opportunity’s expected gain depends only on its own document’s audit probability. Because these expected gains are added, changing which documents are audited together does not change an agent's expected payoff as long as each document's audit probability stays the same.

For the auditor side, we aim to ensure that no individual retains a large gain from manipulation, even when the average gain is small. We therefore minimize the largest individual best-response payoff:
\begin{equation}\label{eq:objective_en}
F(\pi)=\max_{a\in\mathcal A}\phi_a(\pi),\qquad
\min_{q\in\Delta(\mathcal F_B)}F(\pi(q)),
\end{equation}
where $\Delta(\mathcal F_B)$ denotes distributions on feasible schedules. The agent with the largest best-response payoff may change with the audit probabilities. This objective measures incentives, not violation or detection counts.

Having defined the objective, we next ask whether a fixed audit schedule is sufficient to minimize it. A publicly announced schedule leaves every unselected document unaudited, which agents can exploit. Randomizing the schedule can reduce this advantage, as the following example shows.

Consider three documents and agents with opportunity sets $\{d_1,d_2\}$, $\{d_2,d_3\}$, and $\{d_1,d_3\}$. Let all gains and reductions be one, and $B=1$. A fixed policy announces a single audit schedule. Whichever document it selects, some agent has both opportunities unaudited, giving $F=2$. Instead, draw one document uniformly. Every opportunity is audited with probability $1/3$, leaving each agent payoff $2(1-1/3)=4/3$. This example motivates optimizing audit probabilities rather than restricting attention to a single fixed schedule. We now formulate that optimization problem as an LP.

\subsection{Computing optimal audit probabilities}\label{sec:lp}
Substituting the response into the objective gives
\[
\min_{q\in\Delta(\mathcal F_B)}\max_a
\sum_{d\in\delta(a)}[v_{ad}-s_{ad}\pi_d(q)]_+.
\]
Assigning a variable to every schedule can be costly. Since responses depend only on $\pi$, we instead optimize document probabilities and express the objective and feasibility requirements as linear constraints. To bound every agent's payoff, we introduce parameter $t$ and require
\[
\sum_{d\in\delta(a)}[v_{ad}-s_{ad}\pi_d]_+\leq t
\quad(a\in\mathcal A).
\]
Minimizing this common upper bound minimizes the largest payoff. The positive-part operation, however, still needs to be expressed linearly. For each incidence, introduce $z_{ad}$ with
\[
z_{ad}\geq0,\qquad z_{ad}\geq v_{ad}-s_{ad}\pi_d.
\]
Together these require $z_{ad}\geq[v_{ad}-s_{ad}\pi_d]_+$. We can then bound each agent's payoff by $\sum_{d\in\delta(a)}z_{ad}\leq t$. Each $z_{ad}$ is an upper bound on the positive residual gain. We will show that these upper bounds can be chosen equal to the actual gains, so introducing them does not change the optimal value.

The payoff constraints are now linear. We next impose the constraints on the audit probabilities. Every probability lies in $[0,1]$. Since each schedule contains at most $B$ documents, its expected size also satisfies
\[
\sum_d\pi_d=\mathbb E[|S|]\leq B.
\]
Let $P_B=\{\pi\in[0,1]^n:\sum_d\pi_d\leq B\}$. Notice that an expected-size bound does not by itself establish feasibility in every realization. Section~\ref{sec:rounding} shows how to implement every vector in $P_B$ without exceeding the budget in any draw. Here we first optimize over these probability vectors.

Combining these steps gives the LP
\begin{equation}\label{eq:lp_en}
\begin{aligned}
\min_{\pi,z,t}\quad &t\\
\text{s.t.}\quad &\sum_{d\in\delta(a)}z_{ad}\leq t &&(a\in\mathcal A),\\
&z_{ad}+s_{ad}\pi_d\geq v_{ad} &&((a,d)\in\mathcal E),\\
&z_{ad}\geq0 &&((a,d)\in\mathcal E),\\
&\pi\in P_B,\quad t\geq0.
\end{aligned}
\end{equation}
\begin{theorem}[The LP exactly minimizes the maximum individual payoff]\label{thm:exact}
Under the equal-cost assumptions of this section, the LP~\eqref{eq:lp_en} has optimal value
\[
\min_{\pi\in P_B} F(\pi).
\]
If $(\pi^*,z^*,t^*)$ is an optimal LP solution, then $\pi^*$ minimizes $F$ over $P_B$ and $t^*=F(\pi^*)$.
\end{theorem}
\begin{proof}
For any feasible LP solution, the constraints on $z_{ad}$ imply
\[
\phi_a(\pi)=\sum_{d\in\delta(a)}[v_{ad}-s_{ad}\pi_d]_+
\leq\sum_{d\in\delta(a)}z_{ad}\leq t.
\]
Since this holds for every agent, $F(\pi)\leq t$. Thus the LP cannot report a value smaller than the minimum of $F$ over $P_B$.

Conversely, choose any $\pi\in P_B$. Setting $z_{ad}=[v_{ad}-s_{ad}\pi_d]_+$ and $t=F(\pi)$ satisfies all LP constraints. Every candidate probability vector can therefore be represented in the LP with exactly its original objective value. In particular, a minimizer of $F$ gives an LP solution with the same minimum value.

These two directions show equality of the optimal values. For an optimal LP solution, we consequently have
\[
\min_{\pi\in P_B}F(\pi)\leq F(\pi^*)\leq t^*
=\min_{\pi\in P_B}F(\pi).
\]
All inequalities are equalities, proving that $\pi^*$ is an optimizer and $t^*=F(\pi^*)$.
\end{proof}

The LP uses one variable per document, one per incidence, and the common payoff bound $t$. Together with the payoff, probability, and budget constraints, its size is $O(n+|\mathcal A|+|\mathcal E|)$. Standard linear programming algorithms solve it in polynomial time for rational inputs encoded in binary. Its output specifies the optimal audit probabilities; Section~\ref{sec:rounding} explains how to draw an actual schedule from them.

\subsection{Turning probabilities into feasible schedules}\label{sec:rounding}
An LP solution specifies probabilities, but execution requires a concrete schedule within budget. Independent draws can overspend: with $B=1$ and two audit probabilities of $1/2$, both documents are selected with probability $1/4$. We use dependent rounding~\cite{gandhi2006} to coordinate selections while preserving each document's audit probability.

For example, suppose three documents have audit probabilities $(\pi_A,\pi_B,\pi_C)=(0.8,0.7,0.5)$ and the budget is $B=2$. Selecting $\{A,B\}$ with probability $0.5$, $\{A,C\}$ with probability $0.3$, and $\{B,C\}$ with probability $0.2$ meets both requirements. Every schedule contains exactly two documents, and the audit probabilities are $0.5+0.3=0.8$ for $A$, $0.5+0.2=0.7$ for $B$, and $0.3+0.2=0.5$ for $C$. The following proposition shows how to construct such a policy for any probability vector in $P_B$.

\begin{proposition}[Feasible probabilities can be implemented within budget]\label{prop:rounding}
Let $B$ be integer and $\pi\in P_B$. Dependent rounding produces a random schedule $S$ with $|S|\leq B$ in every realization. Each document satisfies $\Pr(d\in S)=\pi_d$.
\end{proposition}
\begin{proof}
We turn $x=\pi$ into a zero--one vector while preserving each entry's expected value and keeping the final number of ones within budget. Whenever at least two entries $x_i,x_j$ lie strictly between zero and one, we increase one and decrease the other by the same amount. Increasing $x_i$ is limited by its distance $1-x_i$ from one and the amount $x_j$ available to decrease; the opposite direction reverses their roles. Thus the largest permitted adjustments are
\[
\alpha=\min\{1-x_i,x_j\},\qquad
\beta=\min\{x_i,1-x_j\}.
\]
The two updates are $(x_i+\alpha,x_j-\alpha)$ and $(x_i-\beta,x_j+\beta)$, with all other entries unchanged. Both stay in $[0,1]$, preserve the sum, and make at least one additional entry zero or one.

We must choose between these updates so that each entry's expected value is preserved. Use the first with probability $p$ and the second with probability $1-p$. Conditional on the current vector, $x_i$ increases by $\alpha$ or decreases by $\beta$, so its expected change is $p\alpha-(1-p)\beta$. Setting this to zero gives
\[
p=\frac{\beta}{\alpha+\beta},\qquad
1-p=\frac{\alpha}{\alpha+\beta}.
\]
The change in $x_j$ is opposite, so its expected change is also zero. For example, $(x_i,x_j)=(0.8,0.7)$ gives $\alpha=0.2$, $\beta=0.3$, and $p=0.6$. The outcomes are $(1,0.5)$ and $(0.5,1)$, and the expected value of $x_i$ remains $0.6\cdot1+0.4\cdot0.5=0.8$.

Repeat while at least two fractional entries remain, leaving integral entries unchanged. Each update removes at least one fractional entry. If a single entry $f\in(0,1)$ remains, $f$ is the current audit probability of its document. Set this entry to one with probability $f$ and to zero otherwise. Its expectation remains $f\cdot1+(1-f)\cdot0=f$. Thus the procedure finishes in at most $n$ steps. Let $X$ be the final binary vector and $S=\{d:X_d=1\}$.

We first verify the budget. Let $L=\sum_d\pi_d\leq B$ be the initial sum of audit probabilities. Paired updates preserve this sum. If no fractional entry remains, all entries are zero or one, so exactly $L$ documents are selected. Otherwise, just before rounding the last entry, let $m$ be the number of ones. These entries contribute $m$ to the sum, the remaining entry contributes $f$, and all zeros contribute nothing. Thus $L=m+f$. Since $m$ is integer and $0<f<1$, we have $m=\lfloor L\rfloor$. Rounding $f$ selects either $m$ or $m+1$ documents, that is, $\lfloor L\rfloor$ or $\lceil L\rceil$. Both are at most $B$ because $B$ is integer and $L\leq B$. For example, $L=2.4$ leaves two ones and $f=0.4$; the final draw selects two or three documents, both within budget $B=3$.

We next verify the selection probabilities. Let $x^{(k)}$ be the vector after step $k$, with $x^{(0)}=\pi$. Regard completed runs as unchanged during subsequent steps, so $x^{(n)}=X$. Every update preserves each entry's expectation conditional on the current vector:
\[
\mathbb E[x_d^{(k+1)}\mid x^{(k)}]=x_d^{(k)}.
\]
Taking expectations gives $\mathbb E[x_d^{(k+1)}]=\mathbb E[x_d^{(k)}]$. Repeating over all steps yields $\mathbb E[X_d]=\pi_d$. Since $X_d$ is one exactly when $d$ is selected,
\[
\Pr(d\in S)=\Pr(X_d=1)=\mathbb E[X_d]=\pi_d.
\]
Every output therefore respects the budget and preserves the prescribed audit probabilities.
\end{proof}

We can now connect the computed optimum to the original policy problem. Every feasible policy yields a vector in $P_B$, and Proposition~\ref{prop:rounding} implements every vector in $P_B$. By Equation~\eqref{eq:response_en}, preserving document audit probabilities preserves every agent's best-response payoff and hence $F$. Applying this construction to the optimizer from Theorem~\ref{thm:exact} therefore gives an optimal policy for~\eqref{eq:objective_en}.

\subsection{Unequal audit costs}\label{sec:strategic_cost}
We now allow unequal audit costs $c_d>0$ and any budget $B\geq0$, while retaining the timing and additive payoffs above. Feasible schedules become $\mathcal F_{c,B}=\{S\subseteq\mathcal D:\sum_{d\in S}c_d\leq B\}$. Agents' best-response values still depend only on document audit probabilities. Every feasible policy satisfies the expected-cost bound
\[
\sum_d c_d\pi_d\leq B.
\]
Unlike equal costs, however, this bound does not characterize all probabilities that can be implemented within budget.

For example, consider two documents with costs two and three and budget three. Probabilities $(0.6,0.6)$ satisfy the expected-cost bound, but no feasible schedule contains both documents. Since the documents cannot be audited together, assigning a 60\% audit probability to the first leaves at most 40\% for the second. Thus both documents cannot have audit probability $0.6$. Replacing the budget constraint in the compact LP by an expected-cost bound therefore gives only a relaxation. The rounding guarantee in Proposition~\ref{prop:rounding} cannot extend to every vector satisfying this bound.

An exact formulation instead assigns probability $q(S)$ to each feasible schedule. Retain the payoff constraints in~\eqref{eq:lp_en}, but replace $\pi\in P_B$ by
\[
\begin{aligned}
q(S)&\geq0 &&(S\in\mathcal F_{c,B}),\\
\sum_{S\in\mathcal F_{c,B}}q(S)&=1,\\
\pi_d&=\sum_{\substack{S\in\mathcal F_{c,B}\\d\in S}}q(S)
&& (d\in\mathcal D).
\end{aligned}
\]
This LP computes an optimal policy, which can be executed by drawing a schedule according to $q$. Every draw respects the budget by construction, so no rounding is needed. The formulation may, however, require exponentially many schedule variables.

The connection to Section~\ref{sec:cost} is through schedule selection: maximizing an additive document score over $\mathcal F_{c,B}$ is a 0--1 knapsack problem. This is also the linear optimization problem over the achievable audit probabilities. The strategic objective still minimizes the largest individual best-response payoff; it is not itself the additive knapsack objective. Unequal costs therefore retain an exact policy formulation, but the compact LP and rounding construction above do not directly carry over. Appendix~\ref{app:strategic-cost} gives the full formulation and further details.

We next ask when assigning different audit probabilities improves on giving every document the same probability.

\section{The (Non)-optimality of Uniform Sampling}\label{sec:sharing}
Uniform sampling gives every document the same audit probability and is a natural starting policy. We ask when it is already optimal and, otherwise, how the sharing structure can guide an improvement. We give an exact optimality condition and construct a feasible improving adjustment when it fails. This also motivates investigating whether repeated adjustments can reach an optimum. Uniform is itself a mixed policy; here we compare uniform and nonuniform audit probabilities.

To examine how the sharing structure affects uniform optimality, we assume equal audit costs, normalized to one, and set $v_{ad}=s_{ad}=1$ for every opportunity. Agents may have different numbers $k_a=|\delta(a)|$ of opportunities. Assume $n\geq2$, integer $0\leq B\leq n$, and at least one incidence. Agents can still exploit all positive-gain opportunities. Since each residual gain is $1-\pi_d\geq0$,
\[
\phi_a(\pi)=k_a-\sum_{d\in\delta(a)}\pi_d,
\qquad F(\pi)=\max_a\phi_a(\pi).
\]

Uniform sampling draws $B$ documents uniformly from all subsets of that size, so each document has probability $B/n$. Each opportunity leaves gain $1-B/n$, giving
\[
\phi_a(\pi^{\mathrm{unif}})=k_a(1-B/n).
\]
Write $K=\max_a k_a$. The largest payoff under uniform sampling is therefore
\[
F(\pi^{\mathrm{unif}})=K(1-B/n).
\]

Let
\[
\mathcal M=\{a:k_a=K\}
\]
be the agents with the most opportunities. We have the following Proposition.

\begin{proposition}[Characterization of uniform optimality]
\label{prop:uniform-opt}
Let $G=(\mathcal{A}\cup\mathcal{D},\mathcal{E})$ with $n=|\mathcal{D}|\ge 2$ and
$\mathcal{E}\neq\emptyset$. Assume equal audit costs normalized to one and $v_{ad}=s_{ad}=1$ for every
$(a,d)\in\mathcal{E}$. Fix an integer budget $B$ with $0<B<n$. Uniform sampling on every document is the optimal strategy for the auditor if and only if there exists a vector of weights
$\alpha=(\alpha_a)_{a\in\mathcal{M}}\in\mathbb{R}^{\mathcal{M}}_{\ge 0}$ such that
\[
  w_d=\sum_{a\in\mathcal{M}:\, d\in\delta(a)} \alpha_a \;=\; \frac{K}{n}
  \qquad \text{for every } d\in\mathcal{D}.
\]
In this case the optimal value is $K(1-B/n)$.
\end{proposition}

\begin{proof}

\textbf{($\leftarrow$)} Suppose the required weights exist. We first show that $\sum_{a\in\mathcal{M}}\alpha_a = 1$. Summing $w_d$ over all documents gives
\[
  \sum_{d\in\mathcal{D}} w_d
  = \sum_{d\in\mathcal{D}} \frac{K}{n}
  = K .
\]
On the other hand, exchanging the order of summation and using
$|\delta(a)| = k_a = K$ for every $a\in\mathcal{M}$,
\[
  \sum_{d\in\mathcal{D}} w_d
  = \sum_{a\in\mathcal{M}} \sum_{d\in\delta(a)} \alpha_a
  = \sum_{a\in\mathcal{M}} |\delta(a)|\,\alpha_a
  = K \sum_{a\in\mathcal{M}} \alpha_a .
\]
Since $\mathcal{E}\neq\emptyset$, we have $K\ge 1$, and comparing the two
expressions yields $\sum_{a\in\mathcal{M}}\alpha_a = 1$.

Hence $\alpha$ assigns nonnegative coefficients summing to one to the agents in
$\mathcal{M}$, so $\sum_{a\in\mathcal{M}}\alpha_a\phi_a(\pi)$ is a convex
combination of their best-response payoffs. For any $\pi\in P_B$, such a
combination cannot exceed the largest of the combined values, which in turn
cannot exceed the largest payoff over all agents:
\[
  F(\pi) = \max_{a\in\mathcal{A}} \phi_a(\pi)
  \;\ge\; \max_{a\in\mathcal{M}} \phi_a(\pi)
  \;\ge\; \sum_{a\in\mathcal{M}} \alpha_a \phi_a(\pi).
\]
Recall that under $v_{ad}=s_{ad}=1$, every residual gain $1-\pi_d$ is
nonnegative, so $\phi_a(\pi) = K - \sum_{d\in\delta(a)}\pi_d$ for every
$a\in\mathcal{M}$. Substituting this expression and exchanging the order of
summation as before,
\begin{align*}
  \sum_{a\in\mathcal{M}} \alpha_a \phi_a(\pi)
  &= K\sum_{a\in\mathcal{M}} \alpha_a
     - \sum_{a\in\mathcal{M}} \sum_{d\in\delta(a)} \alpha_a \pi_d \\
  &= K - \sum_{d\in\mathcal{D}} w_d\, \pi_d
   \;=\; K - \frac{K}{n}\sum_{d\in\mathcal{D}} \pi_d .
\end{align*}
Since $\pi\in P_B$ implies $\sum_{d\in\mathcal{D}}\pi_d \le B$, we obtain
\[
  F(\pi) \;\ge\; K - \frac{K}{n}B \;=\; K\Bigl(1-\frac{B}{n}\Bigr)
  \qquad \text{for every } \pi\in P_B .
\]
On the other hand, under uniform sampling the maximum individual payoff is
$F(\pi^{\mathrm{unif}}) = K(1-B/n)$, and
therefore $F(\pi^{\mathrm{unif}}) \le F(\pi)$ for every $\pi\in P_B$. Uniform
sampling is optimal, with optimal value $K(1-B/n)$. This direction holds for every integer $0\le B\le n$.

\textbf{($\rightarrow$)}
Suppose the required weights do not exist. We prove that uniform can be improved by constructing a feasible adjustment of its probabilities. To lower the maximum payoff, the adjustment must lower all payoffs currently attaining it while keeping the others below that original maximum.

Our goal is to find an adjustment direction $z$ such that
\[
\sum_d z_d=0,\qquad
\sum_{d\in\delta(a)}z_d>0\quad(\forall a\in\mathcal M).
\]
The first condition keeps the probability budget unchanged. The second increases the total audit probability on each agent's documents in $\mathcal M$, thereby lowering its payoff. After finding such a direction, we will choose a sufficiently small adjustment so that probabilities remain feasible and all other payoffs stay below the original maximum. The next steps construct this direction from the sharing arrangement.

\textit{Step 1: represent the connections by zero--one lists.}
For each $a\in\mathcal M$, let $b_a$ record the documents involving that agent. Position $d$ is one if $a$ is involved in document $d$, and zero otherwise. For example, involvement in documents 1 and 3 out of six gives $(1,0,1,0,0,0)$. Each $b_a$ contains exactly $K$ ones. For any adjustment vector $z$, this list selects the relevant entries:
\[
b_a\cdot z=\sum_{d\in\delta(a)}z_d.
\]
Thus the second condition we seek is $b_a\cdot z>0$ for every $a\in\mathcal M$. Here the dot denotes the sum of products of corresponding entries.

A weighted average of these lists adds each position separately. Its $d$th entry is therefore the incident-agent weight sum for document $d$. Define
\[
C=\left\{\sum_{a\in\mathcal M}\alpha_a b_a:
\alpha_a\geq0,\ \sum_{a\in\mathcal M}\alpha_a=1\right\}
\]
and $h=(K/n,\ldots,K/n)$. The set $C$ contains all attainable document weight vectors; $h$ is the desired balanced vector. The assumed failure of the condition means $h\notin C$.

\textit{Step 2: obtain a direction from the closest attainable vector.}
Choose $y\in C$ closest to $h$ in Euclidean distance, and set $z=y-h$. The admissible weights form a compact set and weighted averaging is continuous, so $C$ is compact and a closest point exists. Since $h\notin C$, $z\neq0$.

Write $x\cdot v=\sum_dx_dv_d$ and $\|x\|^2=\sum_dx_d^2$. Every $b_a$ sums to $K$, so its weighted average $y$ also sums to $K$, as does $h$. Consequently,
\[
\sum_dz_d=0,\qquad h\cdot z=(K/n)\sum_dz_d=0.
\]
The first equality will keep the total audit probability unchanged.

\textit{Step 3: show that this direction helps every agent in $\mathcal M$.}
Fix $a\in\mathcal M$ and move a fraction $\lambda$ of the way from $y$ toward $b_a$:
\[
y+\lambda(b_a-y)=(1-\lambda)y+\lambda b_a,
\quad 0\leq\lambda\leq1.
\]
This retains a fraction $1-\lambda$ of the original weights and places an additional weight $\lambda$ on agent $a$. The new weights remain nonnegative and sum to one, so the new vector is still in $C$. This trial direction $b_a-y$ is distinct from the eventual audit adjustment $z=y-h$.

Because $y$ is closest to $h$, the new vector cannot be closer. For $0<\lambda\leq1$,
\[
0\leq\|y+\lambda(b_a-y)-h\|^2-\|y-h\|^2.
\]
Substitute $z=y-h$ and expand the square at each position:
\begin{align*}
0&\leq\sum_d\bigl[(z_d+\lambda(b_{ad}-y_d))^2-z_d^2\bigr]\\
&=2\lambda z\cdot(b_a-y)+\lambda^2\|b_a-y\|^2,
\end{align*}
where $b_{ad}$ is entry $d$ of $b_a$. Divide by positive $\lambda$ and let it approach zero. This gives $z\cdot(b_a-y)\geq0$, hence
\[
b_a\cdot z\geq y\cdot z
=h\cdot z+\|z\|^2=\|z\|^2>0.
\]
If $z\cdot(b_a-y)$ were negative, a sufficiently small move toward $b_a$ would shorten the distance, contradicting the choice of $y$. The inequality $b_a\cdot z>0$ is exactly our second target condition: every agent in $\mathcal M$ receives a positive total adjustment on its documents.

\textit{Step 4: keep the other agents below the original maximum.}
Fix any $0<B<n$ and write $T=K(1-B/n)$ for the uniform maximum. Set
\[
\pi'_d=B/n+\varepsilon z_d.
\]
Because $B/n$ is strictly between zero and one, sufficiently small $\varepsilon>0$ keeps every entry in $[0,1]$. The sum remains $B$ because $\sum_dz_d=0$, so $\pi'\in P_B$. For $a\in\mathcal M$,
\[
\phi_a(\pi')=T-\varepsilon b_a\cdot z
\leq T-\varepsilon\|z\|^2<T.
\]
Agents outside $\mathcal M$ may have increased payoffs, so they need a separate check. Each starts strictly below $T$, with gap
\[
T-\phi_a(\pi^{\mathrm{unif}})=(K-k_a)(1-B/n)>0.
\]
If such agents exist, let $\Delta>0$ be the smallest of these finitely many gaps, and let $R=\max_d|z_d|>0$. The change in any agent's payoff is bounded by
\[
\left|\phi_a(\pi')-\phi_a(\pi^{\mathrm{unif}})\right|
=\varepsilon\left|\sum_{d\in\delta(a)}z_d\right|
\leq\varepsilon nR.
\]
Choose $\varepsilon$ still smaller so that $\varepsilon nR<\Delta/2$. Every agent outside $\mathcal M$ then has payoff below $T-\Delta/2<T$. If all agents belong to $\mathcal M$, this extra restriction is unnecessary.

The agents previously attaining the maximum now have lower payoffs, and everyone else remains below the previous maximum. Hence $F(\pi')<T=F(\pi^{\mathrm{unif}})$. This proves strict improvement at every interior budget; the constructed small adjustment need not itself be optimal.
\end{proof}

The condition tells us whether the initial uniform policy needs adjustment. If it holds, uniform already achieves the optimal value. Otherwise, the proof provides a feasible improving adjustment, and the LP in Section~\ref{sec:lp} computes an optimal nonuniform policy using all agents.

To check the condition, first count each agent's opportunities and identify $\mathcal M$. Then test the linear feasibility conditions
\[
\begin{aligned}
&\alpha_a\geq0\quad(a\in\mathcal M),\qquad
\sum_{a\in\mathcal M}\alpha_a=1,\\
&\sum_{\substack{a\in\mathcal M\\d\in\delta(a)}}\alpha_a=K/n
\quad(d\in\mathcal D).
\end{aligned}
\]
A feasible set of weights certifies uniform optimality. If no such weights exist, a better allocation is possible.

Two cases can be recognized directly. If some document involves no agent in $\mathcal M$, its weight sum is always zero and cannot equal $K/n>0$, so uniform is not optimal at an interior budget. Conversely, if every document involves the same positive number of agents from $\mathcal M$, equal weights on those agents satisfy the condition. 

The constructive direction suggests a possible iterative method starting from uniform. After each update, the agents attaining the maximum may change, and probabilities may reach zero or one. Repeated improvement therefore requires new feasible directions and suitable step sizes. Developing these rules and proving convergence to an optimum remain future work.

\section{Experiments}\label{sec:experiments}
We evaluate whether optimized strategic policies improve on uniform sampling and fixed audit sets, and whether the resulting probabilities can be implemented within budget. We also check the uniform-optimality characterization numerically. All instances are synthetic and use the additive responses from Section~\ref{sec:response}; lower best-response payoffs are better. We use SciPy 1.16.3 with its HiGHS LP solver~\cite{virtanen2020scipy,huangfu2018highs}.

\subsection{Computing and executing strategic policies}\label{sec:exp_policies}
We compare optimal mixed policies with uniform sampling and optimal pure policies. Each instance has 12 documents, six agents, and equal audit costs normalized to one. Each agent independently receives a uniformly sampled set of $k\in\{2,4,6\}$ documents. Gains are drawn uniformly from $\{0.5,1,1.5\}$; each payoff reduction equals its gain times an independent draw from $\{1,1.5,2\}$. Three seeds (3175--3177), three opportunity counts, and budgets three and six give 18 cases. All methods receive identical inputs. Empty documents are excluded from the uniform baseline: each nonempty document has probability $\min\{1,B/n_+\}$, where $n_+$ is their number.

The LP computes the mixed optimum. Exhaustive enumeration of feasible document sets computes the pure optimum. Pure commits to a fixed set before agents act; mixed commits to a distribution and draws the set after they act. For comparison across instances, we divide each payoff by the no-audit value $F(0)=\max_a\sum_{d\in\delta(a)}v_{ad}$. A normalized payoff of $0.234$ means that the largest remaining individual gain is $23.4\%$ of the no-audit maximum; it is not a violation rate.

\begin{table}[t]
\centering\small
\caption{Normalized strategic payoff across all 18 cases (mean $\pm$ sample standard deviation). Lower is better.}
\label{tab:exp_policies}
\begin{tabular}{lr}
\toprule
Policy & $F/F(0)$\\
\midrule
Optimal mixed & $0.234 \pm 0.156$\\
Uniform on nonempty documents & $0.387 \pm 0.189$\\
Optimal pure & $0.463 \pm 0.159$\\
\bottomrule
\end{tabular}
\end{table}

Optimal mixed achieves a strictly smaller payoff than both alternatives in all 18 cases. The comparison with optimal pure policies shows the benefit of randomization, while the comparison with uniform sampling shows the additional benefit of assigning different audit probabilities. These results concern the tested instances, which allow gains and payoff reductions to vary across opportunities. Our characterization of uniform optimality assumes that both equal one, so these experiments do not test that characterization.

To check execution, we run dependent rounding independently 2,000 times for each of the 18 optimized probability vectors. All 36,000 sampled schedules respect their budgets. We also compare each document's observed audit frequency with its prescribed probability. The largest absolute difference is 0.0317, or 3.17 percentage points. Finite-sample frequencies can fluctuate; exact probability preservation follows from Proposition~\ref{prop:rounding}.

\subsection{Checking when uniform sampling is optimal}
\label{sec:exp_uniform}
We check whether Proposition~\ref{prop:uniform-opt} agrees with direct optimization on 494 synthetic graphs, allowing agents to have different opportunity counts. Audit costs, gains, and payoff reductions are all one. Uniform sampling includes every document, including empty ones, as required by the proposition; the baseline in Section~\ref{sec:exp_policies} excludes empty documents. For each graph, we test the weight condition and compare the audit LP optimum with the uniform value $K(1-B/n)$ at every integer budget $0<B<n$. All 2,241 comparisons agree within tolerance $10^{-7}$: uniform sampling is optimal on the 126 graphs satisfying
the condition, whereas nonuniform probabilities strictly improve the outcome on the remaining 368 graphs at every tested budget. These results check numerical consistency with the proved characterization. Appendix~\ref{app:uniform-checks} describes the graph-generation and numerical comparison procedures.

\section{Conclusion}\label{sec:conclusion}
We studied auditing with shared evidence in static and strategic settings. For static detection, counting incidences and counting distinct agents leads to different document-selection objectives. For strategic agents with additive payoffs, we formulate the equal-cost problem as a linear program over document audit probabilities and apply dependent rounding to obtain schedules that respect the budget in every draw. For unequal audit costs, an exact LP over feasible schedules remains available, but may require exponentially many variables. We then show that opportunity and sharing counts alone do not determine whether uniform sampling is optimal. Under equal audit costs, with every gain and payoff reduction set to one, our characterization identifies exactly when uniform sampling suffices, even with unequal opportunity counts. Synthetic experiments check policy execution and numerical consistency with the theoretical results. Together, these results explain how to compute an optimal audit policy and when the connections between agents and documents make nonuniform probabilities necessary.


\appendix
\section*{Appendices}
The set $\delta(a)$ lists agent $a$'s opportunities, $\pi_d$ is document $d$'s audit probability, and $F(\pi)=\max_a\phi_a(\pi)$ is the largest individual best-response payoff. In Appendices A and C, audit costs are equal and normalized to one, gains and payoff reductions are one, and $B$ counts the available audits. Thus $\phi_a(\pi)=|\delta(a)|-\sum_{d\in\delta(a)}\pi_d$ and the feasible probability region is $P_B=\{\pi\in[0,1]^n:\sum_d\pi_d\leq B\}$. Lower payoff values are better. Appendix D explicitly allows unequal costs and general additive payoffs.
\section{Identical counts, different connections}\label{sec:connections}\label{app:connections}
We give the complete comparison of two arrangements with identical agent opportunity counts and document sharing counts. Assume equal audit costs normalized to one and $v_{ad}=s_{ad}=1$ throughout Appendix A. For arrangement $G$, write $F_G^*(B)=\min_{\pi\in P_B}F_G(\pi)$ for its optimal maximum individual payoff at budget $B$. With a fixed budget, increasing audit probabilities on some documents requires reducing them elsewhere if the budget is already fully used. An improvement is possible when the increases outweigh the decreases for the agents whose payoffs determine the maximum. The following example shows how shared documents can make this possible for every agent at once.

\subsection{What is held fixed}
We first give every agent two opportunities, so differences in opportunity counts cannot explain the comparison. Consider five agents, six documents, and $B=3$, with the following arrangements:
\begin{center}
\begin{tabular}{c cc}
\toprule
Agent & Documents in $G_A$ & Documents in $G_B$\\
\midrule
1 & $\{1,2\}$ & $\{1,2\}$\\
2 & $\{2,4\}$ & $\{2,3\}$\\
3 & $\{1,3\}$ & $\{3,4\}$\\
4 & $\{3,5\}$ & $\{1,5\}$\\
5 & $\{1,6\}$ & $\{1,6\}$\\
\bottomrule
\end{tabular}
\end{center}
In both arrangements, documents 1 through 6 involve $(3,2,2,1,1,1)$ agents, respectively. Agent opportunity counts and document sharing counts therefore do not distinguish the arrangements.

Uniform sampling provides a common baseline. Drawing three of the six documents uniformly gives each document probability $1/2$. Every agent has two opportunities, so in either arrangement
\[
\phi_a(\pi^{\mathrm{unif}})=(1-1/2)+(1-1/2)=1.
\]
The maximum payoff is also one. This computes the uniform value, but does not yet establish optimality.

\subsection{The comparison at budget three}
\begin{proposition}[Identical sharing counts can yield different optimal values]\label{prop:matched}
For the two arrangements above at $B=3$,
\[
F_{G_A}^*(3)=1,\qquad F_{G_B}^*(3)=3/4.
\]
Uniform sampling is optimal in $G_A$, whereas nonuniform probabilities improve its value from one to $3/4$ in $G_B$.
\end{proposition}
\begin{proof}
Start with $G_B$. Every agent has exactly one opportunity in document 1 or 3. Always audit these two documents and draw one of the other four uniformly. This uses exactly three audits and gives
\[
\pi=(1,1/4,1,1/4,1/4,1/4).
\]
Each agent has one opportunity audited with certainty and the other audited with probability $1/4$. Compared with uniform sampling, the first probability increases by $1/2$, while the second decreases by only $1/4$. Thus every agent receives a net increase of $1/4$ in its total audit probability, reducing its payoff by $1/4$. Its remaining payoff is $0+(1-1/4)=3/4$.

We must also rule out a better allocation. Let
\[
\eta=\min_a\sum_{d\in\delta(a)}\pi_d
\]
be the smallest total audit probability across agents. Since every agent has two opportunities, the agent receiving the smallest total audit probability has the largest remaining payoff. Hence $F(\pi)=2-\eta$. Each agent's total is at least $\eta$. Adding the totals for agents 1, 3, 4, and 5 gives
\begin{align*}
4\eta&\leq(\pi_1+\pi_2)+(\pi_3+\pi_4)\\
&\quad +(\pi_1+\pi_5)+(\pi_1+\pi_6)\\
&=\sum_{d=1}^6\pi_d+2\pi_1\leq3+2=5.
\end{align*}
Document 1 appears three times in this sum, and every other document appears once. The budget bounds the sum of all probabilities by three, and $\pi_1\leq1$. Thus $\eta\leq5/4$ and every feasible allocation has $F(\pi)\geq3/4$. The constructed policy attains this bound.

Now consider $G_A$. Agents 2, 4, and 5 have disjoint document sets $\{2,4\}$, $\{3,5\}$, and $\{1,6\}$ covering all six documents. Their payoffs are
\[
\begin{aligned}
\phi_2&=2-\pi_2-\pi_4,\\
\phi_4&=2-\pi_3-\pi_5,\\
\phi_5&=2-\pi_1-\pi_6.
\end{aligned}
\]
Adding these payoffs counts every document probability once. Their average consequently satisfies
\[
\frac{\phi_2+\phi_4+\phi_5}{3}
=2-\frac{\sum_{d=1}^6\pi_d}{3}\geq1.
\]
At least one of these agents therefore has payoff at least one. The maximum over all agents is no smaller, so $F_{G_A}(\pi)\geq1$ for every feasible allocation. Uniform sampling attains one and is optimal.
\end{proof}

The table explains why this reallocation works in $G_B$ but fails in $G_A$. In $G_B$, every agent benefits from the increased probability on document 1 or 3. In $G_A$, neither document involves agent 2, so that agent experiences only the decreases. Applying $G_B$'s probabilities unchanged to $G_A$ leaves it payoff $3/4+3/4=3/2$, worse than uniform's value one. The effect of this allocation therefore depends on the connections, even though each document's sharing count is unchanged.

\subsection{Other budgets and the balancing weights}
The comparison extends beyond budget three. For every integer $0\leq B\leq6$,
\[
F_{G_A}^*(B)=2-B/3.
\]
The average-payoff argument for agents 2, 4, and 5 gives the lower bound $2-B/3$, and uniform probabilities $\pi_d=B/6$ attain it for every agent. Thus uniform sampling is optimal at every budget in $G_A$.

For $G_B$, the optimal values are
\[
F_{G_B}^*(B)=
\begin{cases}
2-B/2,&0\leq B\leq2,\\
(6-B)/4,&2\leq B\leq6.
\end{cases}
\]
To verify the first bound, agents 1 and 3 have disjoint sets $\{1,2\}$ and $\{3,4\}$. If every agent receives total audit probability at least $\eta$, then $2\eta\leq\pi_1+\pi_2+\pi_3+\pi_4\leq B$. The four-agent argument in the proof above also gives $4\eta\leq B+2$. Together these imply $\eta\leq\min\{B/2,(B+2)/4\}$. For $B\leq2$, set $\pi_1=\pi_3=B/2$ and the other probabilities to zero. Every agent then receives total $B/2$, attaining the first bound. For $B\geq2$, set $\pi_1=\pi_3=1$ and all four other probabilities to $(B-2)/4$. Every agent receives total $1+(B-2)/4=(B+2)/4$, attaining the second bound. These vectors lie in $P_B$ and are implementable by Proposition~\ref{prop:rounding}.

\begin{center}
\begin{tabular}{c c c}
\toprule
Budget $B$ & $G_A$ optimum / uniform & $G_B$ optimum\\
\midrule
0 & $2$ & $2$\\
1 & $5/3$ & $3/2$\\
2 & $4/3$ & $1$\\
3 & $1$ & $3/4$\\
4 & $2/3$ & $1/2$\\
5 & $1/3$ & $1/4$\\
6 & $0$ & $0$\\
\bottomrule
\end{tabular}
\end{center}
Uniform has the same value $2-B/3$ in both arrangements. The table therefore shows a strict improvement in $G_B$ at each interior budget, while both arrangements agree at zero and full auditing. These are unnormalized payoffs; no division by $F(0)=2$ has been applied.

The weight condition in Proposition~\ref{prop:uniform-opt} explains the same difference. Here $K=2$ and every agent belongs to $\mathcal M$. In $G_A$, assigning weight $1/3$ to agents 2, 4, and 5 and zero to agents 1 and 3 gives every document total weight $1/3=K/n$. Each document belongs to exactly one of these three weighted agents. This supplies a certificate of uniform optimality.

In $G_B$, document 5 involves only agent 4, and document 6 involves only agent 5. Balancing every document at $K/n=1/3$ would therefore require $\alpha_4=\alpha_5=1/3$. But both agents also involve document 1, whose total weight would then be at least $2/3$. It cannot equal $1/3$ with nonnegative weights. Thus the required weights do not exist. The arrangements have the same counts, but only one admits a balancing certificate; this is the structural information that the counts alone omit.

\section{Hardness of distinct-agent detection}\label{app:hardness}
Section~\ref{sec:agent} states that exact optimization of distinct-agent detection is NP-hard even when audit costs, detection probabilities, and agent weights are all one. We give the reduction and explain why it preserves both feasibility and objective values. The result concerns exact optimization; it is consistent with the approximation guarantee in the main manuscript.

\subsection{Mapping maximum coverage to auditing}
A maximum coverage instance consists of a universe $U$, subsets $C_1,\ldots,C_n\subseteq U$, and a limit $k$ on the number of selected subsets. Its objective is to maximize the number of elements in the union of the selected subsets. Create one agent for each element of $U$ and one document $d$ for each subset $C_d$. Connect agent $a$ to document $d$ exactly when $a\in C_d$. Set every document cost to one, every incidence detection probability to one, every agent weight to one, and the audit budget to $B=k$. The construction has $|U|$ agents, $n$ documents, and $\sum_d|C_d|$ incidences, so it is polynomial in the input subset lists.

A selection of at most $k$ subsets corresponds to auditing the same document indices. Conversely, every feasible audit set selects at most $k$ of the original subsets. The two problems therefore have exactly corresponding feasible selections. An agent is detected if and only if its element belongs to at least one selected subset. In the main manuscript's expression for $H_{\mathrm{agent}}$, a selected incidence has detection probability one, so the product of failure probabilities is zero whenever at least one selected document involves that agent. It remains one when no selected document involves the agent. Hence
\[
H_{\mathrm{agent}}(S)=\left|\bigcup_{d\in S}C_d\right|.
\]
Each element contributes one regardless of how many selected subsets contain it, exactly as each agent is counted only once.

For any target value $h$, a coverage selection reaches at least $h$ elements if and only if the corresponding audit set detects at least $h$ distinct agents. Thus an exact polynomial-time algorithm for distinct-agent detection would solve maximum coverage. This proves the claimed NP-hardness. Deterministic detection also satisfies the independence assumption, so the reduction stays within the model used for the submodular guarantee.

\subsection{A small instance of the correspondence}
Let $U=\{1,2,3,4\}$, $C_1=\{1,2,3\}$, $C_2=\{1,2\}$, $C_3=\{4\}$, and $k=2$. The audit graph has four agents and three documents with these same incident-agent sets. Auditing documents 1 and 2 detects agents 1, 2, and 3, giving distinct-agent value three. Agents 1 and 2 appear in both documents but are each counted once. Auditing documents 1 and 3 detects all four agents, giving value four. These values are exactly the sizes of $C_1\cup C_2$ and $C_1\cup C_3$.

For incidence detection, the same two selections instead have values five and four. This illustrates why the reduction applies to the distinct-agent objective: overlapping detections must be counted only once. With incidence detection, document values simply add and the equal-cost problem is solved by selecting the highest scores. The distinct-agent problem must account for the overlap among selected documents, which is the coverage structure captured by the reduction.

\section{Details of the uniform-optimality checks}\label{app:uniform-checks}
We describe the numerical procedures behind Section~\ref{sec:exp_uniform} and the additional checks on the arrangements in Appendix~\ref{app:connections}. All checks in this appendix use equal audit costs normalized to one and $v_{ad}=s_{ad}=1$. The reported experiments used Python 3.13.5, NumPy 2.3.1, and SciPy 1.16.3 with the HiGHS LP solver. We retain the original reported graph and budget counts.

\subsection{Two LP formulations for the matched arrangements}
For $G_A$ and $G_B$, we solve the audit LP at each integer budget $B=0,1,\ldots,6$. Since residual gains are $1-\pi_d\geq0$, the positive-part variables can be omitted in this special case. The LP over document probabilities is
\[
\begin{aligned}
\min_{\pi,t}\quad&t\\
\text{s.t.}\quad&|\delta(a)|-\sum_{d\in\delta(a)}\pi_d\leq t
&& (a\in\mathcal A),\\
&\sum_d\pi_d\leq B,\\
&0\leq\pi_d\leq1 && (d\in\mathcal D),\\
&t\geq0.
\end{aligned}
\]
The budget constrains the sum of document probabilities, and each agent contributes one upper-bound constraint on its remaining payoff.

Independently, enumerate every feasible schedule $S\subseteq\mathcal D$ with $|S|\leq B$, including the empty schedule. Give each schedule a variable $q(S)$ and solve
\[
\begin{aligned}
\min_{q,t}\quad&t\\
\text{s.t.}\quad&\sum_{S\in\mathcal F_B}q(S)|\delta(a)\setminus S|\leq t
&& (a\in\mathcal A),\\
&\sum_{S\in\mathcal F_B}q(S)=1,\\
&q(S)\geq0 && (S\in\mathcal F_B),\\
&t\geq0.
\end{aligned}
\]
There are $\sum_{j=0}^B\binom6j$ schedule variables, at most 64. The coefficient $|\delta(a)\setminus S|$ is the number of agent $a$'s opportunities left unaudited in schedule $S$. Averaging this coefficient over $q$ gives $|\delta(a)|-\sum_{d\in\delta(a)}\pi_d$. This equality makes the schedule LP valid here. Agents respond to the announced distribution before the draw; this formulation does not allow a separate response to each realized schedule. For general gains and reductions, the positive-part payoff must instead be evaluated from the marginals, as in Appendix~\ref{app:strategic-cost}.

The two formulations agree within $10^{-7}$ on all 14 graph--budget cases. Their values match the table and formulas in Appendix~\ref{app:connections}. At budget three they give one for $G_A$ and $3/4$ for $G_B$. Across the interior budgets, the comparison confirms uniform optimality for $G_A$ and a strict improvement for $G_B$.

\subsection{Generating the 494 graphs}
We represent each graph by a zero--one matrix $A$ with one row per agent and one column per document. Entry $A_{ad}=1$ records an incidence. A row therefore specifies the agent's entire opportunity set; its sum is $k_a$. Empty rows represent agents with no opportunities, and empty columns represent documents involving no agents.

For $n=2$ and $n=3$, enumerate all $2^n-1$ nonzero binary rows. Choose every nonempty family of these rows, placing one agent in the graph for each chosen row. The number of graphs is $2^{2^n-1}-1$, giving seven graphs for $n=2$ and 127 for $n=3$. For example, at $n=2$ the available rows represent $\{1\}$, $\{2\}$, and $\{1,2\}$; all seven nonempty selections from this three-item list are used. This procedure covers every family of distinct nonempty neighborhoods at these sizes. It excludes repeated neighborhoods and isolated agents, but may still produce empty documents.

Initialize NumPy's generator with seed 3175 using \texttt{default\_rng}. For each $n=4,5,\ldots,9$, generate 60 graphs in order. First draw the agent count $m$ uniformly from the integers two through 15. Then draw an $m\times n$ matrix of independent zeros and ones, each with probability $1/2$. The implementation uses \texttt{rng.integers} for both draws, with the half-open integer ranges $[2,16)$ and $[0,2)$, respectively. If every matrix entry is zero, set $A_{1,1}=1$ so that $K>0$. These 360 graphs allow repeated neighborhoods, isolated agents, and empty documents. Together with the 134 enumerated graphs, the collection contains 494 graphs.

\begin{center}
\begin{tabular}{l r r}
\toprule
Graph group & Graphs & Budget checks\\
\midrule
Enumerated, $n=2$ & 7 & 7\\
Enumerated, $n=3$ & 127 & 254\\
Random, $n=4,\ldots,9$ & 360 & 1,980\\
\midrule
Total & 494 & 2,241\\
\bottomrule
\end{tabular}
\end{center}

\subsection{Checking the weights and comparing objective values}
For each matrix, compute $K=\max_a k_a$ and retain all rows with sum $K$. These rows identify $\mathcal M$, the agents whose payoffs attain the uniform maximum. Assign one weight variable to each of these agents and test
\[
\begin{aligned}
&\alpha_a\geq0\quad(a\in\mathcal M),\qquad
\sum_{a\in\mathcal M}\alpha_a=1,\\
&\sum_{a\in\mathcal M}A_{ad}\alpha_a=K/n
\quad(d\in\mathcal D).
\end{aligned}
\]
The feasibility LP uses a zero objective. Its equality rows are the transpose of the retained incidence matrix, followed by a row of ones for weight normalization. The corresponding right-hand sides are $K/n$ for each document and one for the final row. Feasibility is determined by the solver's success status. These weights test uniform optimality; agents outside $\mathcal M$ are still included when solving the audit LP.

Separately, solve the document-probability LP above at every integer budget $B=1,\ldots,n-1$, using all agent rows. Let $t^*$ be its optimum and $u=K(1-B/n)$ the uniform value. Record the difference $g=u-t^*$. The uniform vector $\pi_d=B/n$ is feasible, so $g$ should be nonnegative apart from numerical error. When the weight test is feasible, the prediction is equality, tested using $|g|<10^{-7}$. When the weight test is infeasible, the prediction is a strict improvement, with $g>10^{-7}$ in the reported comparisons. Differences below this tolerance are not interpreted as evidence of a strict improvement.

Uniform sampling includes all $n$ documents, even empty ones. An empty document consumes an audit opportunity when selected but reduces no agent's payoff. Removing it would change both the baseline probabilities and the weight equations, and would test a different policy. This convention agrees with Proposition~\ref{prop:uniform-opt}. The practical baseline in the strategic-policy experiments excludes empty documents, as stated in the main manuscript.

\subsection{Reading the reported outcomes}
Each graph with $n$ documents contributes $n-1$ interior-budget comparisons. The enumerated graphs contribute $7+2\cdot127=261$. The random graphs contribute $60\sum_{n=4}^9(n-1)=1,980$. The resulting 2,241 comparisons are budget checks, not 2,241 different graphs.

Of the 494 graphs, 126 admit the balancing weights and 368 do not. For each graph in the first group, every tested interior budget gives the uniform optimum. For each graph in the second group, every tested interior budget gives a strictly smaller LP optimum. No comparison contradicts the characterization within the stated tolerance. Budgets zero and full auditing are excluded from this weight test because uniform is optimal at those endpoints regardless of whether balancing weights exist; they are included in the separate matched-arrangement checks.

These results check two implementations of the theoretical prediction against each other on a specified finite collection. They do not replace the proof in the main manuscript. The graph-generation scheme is not a model of any application population, so the proportion $126/494$ is not an estimate of how often uniform sampling is optimal in practice. The checks also do not establish running-time guarantees or robustness to errors in estimated gains and payoff reductions.

\section{Details of the unequal-cost strategic formulation}\label{app:strategic-cost}
Section~\ref{sec:strategic_cost} allows unequal document costs while retaining the announcement, action, and audit-draw order. We give the full LP, verify its objective, and explain the connection to knapsack. Throughout Appendix D, $c_d>0$, $B\geq0$, and the gains $v_{ad}$ and expected payoff reductions $s_{ad}$ are nonnegative and additive.

\subsection{An average-cost bound does not ensure implementation}
Let $\mathcal F_{c,B}=\{S\subseteq\mathcal D:\sum_{d\in S}c_d\leq B\}$ be the feasible schedules. Any distribution supported on this set has marginals satisfying $\sum_dc_d\pi_d\leq B$, because its average cost cannot exceed the budget. The converse need not hold.

Consider costs $(2,3)$ and budget three. The feasible schedules are $\varnothing$, $\{1\}$, and $\{2\}$. Both documents cannot appear in the same draw. Consequently $\pi_1=q(\{1\})$, $\pi_2=q(\{2\})$, and $\pi_1+\pi_2\leq1$. The vector $(0.6,0.6)$ passes the average-cost test $2(0.6)+3(0.6)=3$ but violates this necessary probability-sum constraint. Assigning probability $0.6$ to auditing document 1 leaves at most $0.4$ for document 2. In contrast, $(0.6,0.4)$ is implemented by auditing document 1 with probability $0.6$ and document 2 with probability $0.4$; each draw costs either two or three.

The difference can affect the optimized payoff as well as implementation. Suppose one agent has only document 1, another has only document 2, and both opportunities have $v=s=1$. The average-cost relaxation attains $F=0.4$ at $(0.6,0.6)$: bounding both payoffs by $t$ requires $\pi_1,\pi_2\geq1-t$, and the average-cost bound then requires $5(1-t)\leq3$. An actual policy also requires $\pi_1+\pi_2\leq1$, yielding $2(1-t)\leq1$ and hence $t\geq0.5$. Auditing each document with probability $0.5$ attains $0.5$. Thus the relaxation can report a value strictly below every executable policy.

\subsection{The full LP and its implementation}
Introduce $q(S)$ for every feasible schedule and retain document probabilities $\pi_d$, incidence variables $z_{ad}$, and the common payoff bound $t$. The exact formulation is
\[
\begin{aligned}
\min_{q,\pi,z,t}\quad&t\\
\text{s.t.}\quad&\sum_{d\in\delta(a)}z_{ad}\leq t
&& (a\in\mathcal A),\\
&z_{ad}+s_{ad}\pi_d\geq v_{ad}
&& ((a,d)\in\mathcal E),\\
&z_{ad}\geq0 && ((a,d)\in\mathcal E),\\
&\pi_d=\sum_{\substack{S\in\mathcal F_{c,B}\\d\in S}}q(S)
&& (d\in\mathcal D),\\
&\sum_{S\in\mathcal F_{c,B}}q(S)=1,\\
&q(S)\geq0 && (S\in\mathcal F_{c,B}),\\
&t\geq0.
\end{aligned}
\]
The probability bounds $0\leq\pi_d\leq1$ follow from the distribution constraints. A separate average-cost constraint is also unnecessary: all schedules receiving positive probability already satisfy the budget.

For any feasible LP solution, $z_{ad}\geq[v_{ad}-s_{ad}\pi_d]_+$, so every agent's best-response payoff is at most $t$. The marginals come from a feasible distribution $q$, hence the LP describes an executable policy. Conversely, any feasible policy supplies $q$ and its marginals; setting $z_{ad}=[v_{ad}-s_{ad}\pi_d]_+$ and $t=F(\pi)$ satisfies the LP with exactly the policy's objective value. These two directions show that the LP optimum equals the optimal policy value.

After solving the LP, draw a schedule according to the optimized $q$. Budget feasibility follows from the definition of $\mathcal F_{c,B}$ and each document's audit probability equals its prescribed marginal. This execution step uses a distribution that has already been computed. Computing that distribution is the difficulty: the LP has one probability variable for each feasible schedule, and their number can be exponential in $n$. The equal-cost result avoids this enumeration by using the simple region $P_B$ and dependent rounding. The example above shows why the same guarantee cannot be applied to every vector satisfying only the unequal-cost average bound.

\subsection{What the knapsack connection establishes}
For additive document scores $w_d$, maximize $\sum_dw_d\pi_d$ over feasible policies. Substituting the marginals gives
\[
\sum_dw_d\pi_d(q)
=\sum_{S\in\mathcal F_{c,B}}q(S)\sum_{d\in S}w_d.
\]
This is an average of feasible schedules' scores. Its maximum is attained by placing all probability on a highest-scoring feasible schedule. Selecting that schedule solves
\[
\max_{x\in\{0,1\}^n}\ \sum_dw_dx_d
\quad\text{s.t.}\quad\sum_dc_dx_d\leq B,
\]
which is 0--1 knapsack. With integer costs and budget, this linear selection problem admits the $O(nB)$ dynamic program discussed in Section~\ref{sec:cost}.

This connection concerns linear optimization over feasible schedules or their achievable marginals. The strategic objective $F(\pi)$ remains the maximum of agents' positive-part payoff sums, so a single additive-score knapsack calculation does not replace the full strategic optimization. The exponential size described above is a property of the displayed schedule LP; it is not a proof that every possible unequal-cost algorithm must take exponential time.

\begin{thebibliography}{32}


\ifx \showCODEN    \undefined \def \showCODEN     #1{\unskip}     \fi
\ifx \showISBNx    \undefined \def \showISBNx     #1{\unskip}     \fi
\ifx \showISBNxiii \undefined \def \showISBNxiii  #1{\unskip}     \fi
\ifx \showISSN     \undefined \def \showISSN      #1{\unskip}     \fi
\ifx \showLCCN     \undefined \def \showLCCN      #1{\unskip}     \fi
\ifx \shownote     \undefined \def \shownote      #1{#1}          \fi
\ifx \showarticletitle \undefined \def \showarticletitle #1{#1}   \fi
\ifx \showURL      \undefined \def \showURL       {\relax}        \fi
\providecommand\bibfield[2]{#2}
\providecommand\bibinfo[2]{#2}
\providecommand\natexlab[1]{#1}
\providecommand\showeprint[2][]{arXiv:#2}

\bibitem[Bahamondes and Dahan(2025)]%
        {bahamondes2025inspection}
\bibfield{author}{\bibinfo{person}{Basti{\'a}n Bahamondes} {and}
  \bibinfo{person}{Mathieu Dahan}.} \bibinfo{year}{2025}\natexlab{}.
\newblock \bibinfo{title}{{Inspection Game with Location-Specific Detection
  Capabilities: Exact and Approximate Algorithms for Strategic Resource
  Coordination}}.
\newblock \bibinfo{howpublished}{arXiv:2404.11545, version 2}.
\newblock
\urldef\tempurl%
\url{https://arxiv.org/abs/2404.11545v2}
\showURL{%
\tempurl}


\bibitem[Bai et~al\mbox{.}(2025)]%
        {bai2025mixed}
\bibfield{author}{\bibinfo{person}{Rufan Bai}, \bibinfo{person}{Haoxing Lin},
  \bibinfo{person}{Xiaowei Wu}, \bibinfo{person}{Minming Li}, {and}
  \bibinfo{person}{Weijia Jia}.} \bibinfo{year}{2025}\natexlab{}.
\newblock \showarticletitle{{On the Computation of Mixed Strategies for
  Security Games with General Defending Requirements}}.
\newblock \bibinfo{journal}{\emph{Artificial Intelligence}}
  \bibinfo{volume}{341} (\bibinfo{year}{2025}), \bibinfo{pages}{104297}.
\newblock
\href{https://doi.org/10.1016/j.artint.2025.104297}{doi:\nolinkurl{10.1016/j.artint.2025.104297}}


\bibitem[Bai et~al\mbox{.}(2022)]%
        {bai2022mixed}
\bibfield{author}{\bibinfo{person}{Rufan Bai}, \bibinfo{person}{Haoxing Lin},
  \bibinfo{person}{Xinyu Yang}, \bibinfo{person}{Xiaowei Wu},
  \bibinfo{person}{Minming Li}, {and} \bibinfo{person}{Weijia Jia}.}
  \bibinfo{year}{2022}\natexlab{}.
\newblock \showarticletitle{{Mixed Strategies for Security Games with General
  Defending Requirements}}. In \bibinfo{booktitle}{\emph{Proceedings of the
  Thirty-First International Joint Conference on Artificial Intelligence}}.
  \bibinfo{pages}{46--52}.
\newblock
\href{https://doi.org/10.24963/ijcai.2022/7}{doi:\nolinkurl{10.24963/ijcai.2022/7}}


\bibitem[Blocki et~al\mbox{.}(2013)]%
        {blocki2013audit}
\bibfield{author}{\bibinfo{person}{Jeremiah Blocki}, \bibinfo{person}{Nicolas
  Christin}, \bibinfo{person}{Anupam Datta}, \bibinfo{person}{Ariel~D.
  Procaccia}, {and} \bibinfo{person}{Arunesh Sinha}.}
  \bibinfo{year}{2013}\natexlab{}.
\newblock \showarticletitle{{Audit Games}}. In
  \bibinfo{booktitle}{\emph{Proceedings of the 23rd International Joint
  Conference on Artificial Intelligence}}. \bibinfo{pages}{41--47}.
\newblock


\bibitem[Blocki et~al\mbox{.}(2015)]%
        {blocki2015multiple}
\bibfield{author}{\bibinfo{person}{Jeremiah Blocki}, \bibinfo{person}{Nicolas
  Christin}, \bibinfo{person}{Anupam Datta}, \bibinfo{person}{Ariel~D.
  Procaccia}, {and} \bibinfo{person}{Arunesh Sinha}.}
  \bibinfo{year}{2015}\natexlab{}.
\newblock \showarticletitle{{Audit Games with Multiple Defender Resources}}. In
  \bibinfo{booktitle}{\emph{Proceedings of the 29th AAAI Conference on
  Artificial Intelligence}}. \bibinfo{pages}{791--797}.
\newblock
\href{https://doi.org/10.1609/aaai.v29i1.9317}{doi:\nolinkurl{10.1609/aaai.v29i1.9317}}


\bibitem[Boone and Dahan(2025)]%
        {boone2025inspection}
\bibfield{author}{\bibinfo{person}{J.~Haden Boone} {and}
  \bibinfo{person}{Mathieu Dahan}.} \bibinfo{year}{2025}\natexlab{}.
\newblock \showarticletitle{{Inspection Game With Imperfect Detection
  Technology}}.
\newblock \bibinfo{journal}{\emph{Naval Research Logistics}}
  \bibinfo{volume}{72} (\bibinfo{year}{2025}), \bibinfo{pages}{694--712}.
\newblock
\href{https://doi.org/10.1002/nav.22241}{doi:\nolinkurl{10.1002/nav.22241}}


\bibitem[Boyd and Vandenberghe(2004)]%
        {boyd2004convex}
\bibfield{author}{\bibinfo{person}{Stephen Boyd} {and} \bibinfo{person}{Lieven
  Vandenberghe}.} \bibinfo{year}{2004}\natexlab{}.
\newblock \bibinfo{booktitle}{\emph{{Convex Optimization}}}.
\newblock \bibinfo{publisher}{Cambridge University Press}.
\newblock
\urldef\tempurl%
\url{https://www.seas.ucla.edu/~vandenbe/cvxbook.html}
\showURL{%
\tempurl}


\bibitem[{C\'{a}mara de Diputados del H. Congreso de la Uni\'{o}n}(2014)]%
        {cff2014art69b}
\bibfield{author}{\bibinfo{person}{{C\'{a}mara de Diputados del H. Congreso de
  la Uni\'{o}n}}.} \bibinfo{year}{2014}\natexlab{}.
\newblock \bibinfo{title}{C\'{o}digo Fiscal de la Federaci\'{o}n, Art\'{i}culo
  69-{B}: Presunci\'{o}n de operaciones inexistentes}.
\newblock \bibinfo{howpublished}{Diario Oficial de la Federaci\'{o}n}.
\newblock
\shownote{Added by decree published December 9, 2013; in force since January 1,
  2014}.
\newblock
\urldef\tempurl%
\url{https://www.diputados.gob.mx/LeyesBiblio/pdf/CFF.pdf}
\showURL{%
\tempurl}


\bibitem[Chung et~al\mbox{.}(1988)]%
        {chung1988fractional}
\bibfield{author}{\bibinfo{person}{F.~R.~K. Chung}, \bibinfo{person}{Z.
  F{\"u}redi}, \bibinfo{person}{M.~R. Garey}, {and} \bibinfo{person}{R.~L.
  Graham}.} \bibinfo{year}{1988}\natexlab{}.
\newblock \showarticletitle{{On the Fractional Covering Number of
  Hypergraphs}}.
\newblock \bibinfo{journal}{\emph{SIAM Journal on Discrete Mathematics}}
  \bibinfo{volume}{1} (\bibinfo{year}{1988}).
\newblock
\href{https://doi.org/10.1137/0401005}{doi:\nolinkurl{10.1137/0401005}}


\bibitem[Conitzer and Sandholm(2006)]%
        {conitzer2006commit}
\bibfield{author}{\bibinfo{person}{Vincent Conitzer} {and}
  \bibinfo{person}{Tuomas Sandholm}.} \bibinfo{year}{2006}\natexlab{}.
\newblock \showarticletitle{{Computing the Optimal Strategy to Commit To}}. In
  \bibinfo{booktitle}{\emph{Proceedings of the 7th ACM Conference on Electronic
  Commerce}}. \bibinfo{pages}{82--90}.
\newblock
\href{https://doi.org/10.1145/1134707.1134717}{doi:\nolinkurl{10.1145/1134707.1134717}}


\bibitem[Gan et~al\mbox{.}(2015)]%
        {gan2015externalities}
\bibfield{author}{\bibinfo{person}{Jiarui Gan}, \bibinfo{person}{Bo An}, {and}
  \bibinfo{person}{Yevgeniy Vorobeychik}.} \bibinfo{year}{2015}\natexlab{}.
\newblock \showarticletitle{{Security Games with Protection Externalities}}. In
  \bibinfo{booktitle}{\emph{Proceedings of the 29th AAAI Conference on
  Artificial Intelligence}}. \bibinfo{pages}{914--920}.
\newblock


\bibitem[Gandhi et~al\mbox{.}(2006)]%
        {gandhi2006}
\bibfield{author}{\bibinfo{person}{R. Gandhi}, \bibinfo{person}{S. Khuller},
  \bibinfo{person}{S. Parthasarathy}, {and} \bibinfo{person}{A. Srinivasan}.}
  \bibinfo{year}{2006}\natexlab{}.
\newblock \showarticletitle{{Dependent Rounding and Its Applications to
  Approximation Algorithms}}.
\newblock \bibinfo{journal}{\emph{J. ACM}} \bibinfo{volume}{53},
  \bibinfo{number}{3} (\bibinfo{year}{2006}), \bibinfo{pages}{324--360}.
\newblock


\bibitem[Gartenberg et~al\mbox{.}(2026)]%
        {gartenberg2026more}
\bibfield{author}{\bibinfo{person}{Claudine Gartenberg},
  \bibinfo{person}{Sharique Hasan}, \bibinfo{person}{Alex Murray}, {and}
  \bibinfo{person}{Lamar Pierce}.} \bibinfo{year}{2026}\natexlab{}.
\newblock \showarticletitle{More Versus Better: Artificial Intelligence,
  Incentives, and the Emerging Crisis in Peer Review}.
\newblock \bibinfo{journal}{\emph{Organization Science}} \bibinfo{volume}{37},
  \bibinfo{number}{3} (\bibinfo{year}{2026}).
\newblock
\shownote{Editorial. Published online in Articles in Advance, April 27, 2026}.
\newblock
\href{https://doi.org/10.1287/orsc.2026.ed.v37.n3}{doi:\nolinkurl{10.1287/orsc.2026.ed.v37.n3}}


\bibitem[Hanson et~al\mbox{.}(2024)]%
        {hanson2024strain}
\bibfield{author}{\bibinfo{person}{Mark~A. Hanson}, \bibinfo{person}{Pablo
  G{\'o}mez~Barreiro}, \bibinfo{person}{Paolo Crosetto}, {and}
  \bibinfo{person}{Dan Brockington}.} \bibinfo{year}{2024}\natexlab{}.
\newblock \showarticletitle{The Strain on Scientific Publishing}.
\newblock \bibinfo{journal}{\emph{Quantitative Science Studies}}
  \bibinfo{volume}{5}, \bibinfo{number}{4} (\bibinfo{year}{2024}),
  \bibinfo{pages}{823--843}.
\newblock
\href{https://doi.org/10.1162/qss_a_00327}{doi:\nolinkurl{10.1162/qss_a_00327}}


\bibitem[Huangfu and Hall(2018)]%
        {huangfu2018highs}
\bibfield{author}{\bibinfo{person}{Qi Huangfu} {and}
  \bibinfo{person}{J.~A.~Julian Hall}.} \bibinfo{year}{2018}\natexlab{}.
\newblock \showarticletitle{{Parallelizing the Dual Revised Simplex Method}}.
\newblock \bibinfo{journal}{\emph{Mathematical Programming Computation}}
  \bibinfo{volume}{10} (\bibinfo{year}{2018}), \bibinfo{pages}{119--142}.
\newblock
\href{https://doi.org/10.1007/s12532-017-0130-5}{doi:\nolinkurl{10.1007/s12532-017-0130-5}}


\bibitem[Kessler(2025)]%
        {kessler2025employers}
\bibfield{author}{\bibinfo{person}{Sarah Kessler}.}
  \bibinfo{year}{2025}\natexlab{}.
\newblock \bibinfo{title}{Employers Are Buried in {A.I.}-Generated
  R\'{e}sum\'{e}s}.
\newblock \bibinfo{howpublished}{The New York Times (DealBook)}.
\newblock
\shownote{Accessed: 2026-10-09}.
\newblock
\urldef\tempurl%
\url{https://www.nytimes.com/2025/06/21/business/dealbook/ai-job-applications.html}
\showURL{%
\tempurl}


\bibitem[Khuller et~al\mbox{.}(1999)]%
        {khuller1999coverage}
\bibfield{author}{\bibinfo{person}{Samir Khuller}, \bibinfo{person}{Anna Moss},
  {and} \bibinfo{person}{Joseph Naor}.} \bibinfo{year}{1999}\natexlab{}.
\newblock \showarticletitle{{The Budgeted Maximum Coverage Problem}}.
\newblock \bibinfo{journal}{\emph{Inform. Process. Lett.}}
  \bibinfo{volume}{70} (\bibinfo{year}{1999}), \bibinfo{pages}{39--45}.
\newblock
\href{https://doi.org/10.1016/S0020-0190(99)00031-9}{doi:\nolinkurl{10.1016/S0020-0190(99)00031-9}}


\bibitem[Kiekintveld et~al\mbox{.}(2009)]%
        {kiekintveld2009massive}
\bibfield{author}{\bibinfo{person}{Christopher Kiekintveld},
  \bibinfo{person}{Manish Jain}, \bibinfo{person}{Jason Tsai},
  \bibinfo{person}{James Pita}, \bibinfo{person}{Fernando Ordonez}, {and}
  \bibinfo{person}{Milind Tambe}.} \bibinfo{year}{2009}\natexlab{}.
\newblock \showarticletitle{{Computing Optimal Randomized Resource Allocations
  for Massive Security Games}}. In \bibinfo{booktitle}{\emph{Proceedings of the
  8th International Conference on Autonomous Agents and Multiagent Systems}}.
  \bibinfo{pages}{689--696}.
\newblock


\bibitem[Korzhyk et~al\mbox{.}(2011)]%
        {korzhyk2011multiple}
\bibfield{author}{\bibinfo{person}{Dmytro Korzhyk}, \bibinfo{person}{Vincent
  Conitzer}, {and} \bibinfo{person}{Ronald Parr}.}
  \bibinfo{year}{2011}\natexlab{}.
\newblock \showarticletitle{{Security Games with Multiple Attacker Resources}}.
  In \bibinfo{booktitle}{\emph{Proceedings of the 22nd International Joint
  Conference on Artificial Intelligence}}. \bibinfo{pages}{273--279}.
\newblock
\href{https://doi.org/10.5591/978-1-57735-516-8/IJCAI11-056}{doi:\nolinkurl{10.5591/978-1-57735-516-8/IJCAI11-056}}


\bibitem[Nemhauser et~al\mbox{.}(1978)]%
        {nemhauser1978}
\bibfield{author}{\bibinfo{person}{G.~L. Nemhauser}, \bibinfo{person}{L.~A.
  Wolsey}, {and} \bibinfo{person}{M.~L. Fisher}.}
  \bibinfo{year}{1978}\natexlab{}.
\newblock \showarticletitle{{An Analysis of Approximations for Maximizing
  Submodular Set Functions---I}}.
\newblock \bibinfo{journal}{\emph{Mathematical Programming}}
  \bibinfo{volume}{14} (\bibinfo{year}{1978}), \bibinfo{pages}{265--294}.
\newblock


\bibitem[Paruchuri et~al\mbox{.}(2008)]%
        {paruchuri2008bayesian}
\bibfield{author}{\bibinfo{person}{Praveen Paruchuri},
  \bibinfo{person}{Jonathan~P. Pearce}, \bibinfo{person}{Janusz Marecki},
  \bibinfo{person}{Milind Tambe}, \bibinfo{person}{Fernando Ordonez}, {and}
  \bibinfo{person}{Sarit Kraus}.} \bibinfo{year}{2008}\natexlab{}.
\newblock \showarticletitle{{Playing Games for Security: An Efficient Exact
  Algorithm for Solving Bayesian Stackelberg Games}}. In
  \bibinfo{booktitle}{\emph{Proceedings of the 7th International Conference on
  Autonomous Agents and Multiagent Systems}}. \bibinfo{pages}{895--902}.
\newblock


\bibitem[{Rotherham, Doncaster, South Humber NHS Foundation Trust}(2025)]%
        {rdash2025audit}
\bibfield{author}{\bibinfo{person}{{Rotherham, Doncaster, South Humber NHS
  Foundation Trust}}.} \bibinfo{year}{2025}\natexlab{}.
\newblock \bibinfo{title}{{Confidentiality audit procedure}}.
\newblock
\urldef\tempurl%
\url{https://www.rdash.nhs.uk/policies/confidentiality-audit-procedure/}
\showURL{%
\tempurl}


\bibitem[Schrijver(2003)]%
        {schrijver2003combinatorial}
\bibfield{author}{\bibinfo{person}{Alexander Schrijver}.}
  \bibinfo{year}{2003}\natexlab{}.
\newblock \bibinfo{booktitle}{\emph{{Combinatorial Optimization: Polyhedra and
  Efficiency}}}.
\newblock \bibinfo{publisher}{Springer}.
\newblock


\bibitem[Sinha et~al\mbox{.}(2018)]%
        {sinha2018survey}
\bibfield{author}{\bibinfo{person}{Arunesh Sinha}, \bibinfo{person}{Fei Fang},
  \bibinfo{person}{Bo An}, \bibinfo{person}{Christopher Kiekintveld}, {and}
  \bibinfo{person}{Milind Tambe}.} \bibinfo{year}{2018}\natexlab{}.
\newblock \showarticletitle{{Stackelberg Security Games: Looking Beyond a
  Decade of Success}}. In \bibinfo{booktitle}{\emph{Proceedings of the 27th
  International Joint Conference on Artificial Intelligence}}.
  \bibinfo{pages}{5494--5501}.
\newblock
\href{https://doi.org/10.24963/ijcai.2018/775}{doi:\nolinkurl{10.24963/ijcai.2018/775}}


\bibitem[Sviridenko(2004)]%
        {sviridenko2004}
\bibfield{author}{\bibinfo{person}{M. Sviridenko}.}
  \bibinfo{year}{2004}\natexlab{}.
\newblock \showarticletitle{{A note on maximizing a submodular set function
  subject to a knapsack constraint}}.
\newblock \bibinfo{journal}{\emph{Operations Research Letters}}
  \bibinfo{volume}{32}, \bibinfo{number}{1} (\bibinfo{year}{2004}),
  \bibinfo{pages}{41--43}.
\newblock


\bibitem[Tambe(2011)]%
        {tambe2011security}
\bibfield{author}{\bibinfo{person}{Milind Tambe}.}
  \bibinfo{year}{2011}\natexlab{}.
\newblock \bibinfo{booktitle}{\emph{{Security and Game Theory: Algorithms,
  Deployed Systems, Lessons Learned}}}.
\newblock \bibinfo{publisher}{Cambridge University Press}.
\newblock
\href{https://doi.org/10.1017/CBO9780511973031}{doi:\nolinkurl{10.1017/CBO9780511973031}}


\bibitem[{U.S. Department of Health, Human Services}(2011)]%
        {hhs2011ucla}
\bibfield{author}{\bibinfo{person}{{U.S. Department of Health, Human
  Services}}.} \bibinfo{year}{2011}\natexlab{}.
\newblock \bibinfo{title}{{{UCLA Health System}: Employee Snooping on Celebrity
  Patient Records Resolution Agreement}}.
\newblock
\urldef\tempurl%
\url{https://www.hhs.gov/hipaa/for-professionals/compliance-enforcement/examples/ucla-health-system/index.html}
\showURL{%
\tempurl}


\bibitem[Van~Vlasselaer et~al\mbox{.}(2017)]%
        {vanvlasselaer2017gotcha}
\bibfield{author}{\bibinfo{person}{V{\'e}ronique Van~Vlasselaer},
  \bibinfo{person}{Tina Eliassi-Rad}, \bibinfo{person}{Leman Akoglu},
  \bibinfo{person}{Monique Snoeck}, {and} \bibinfo{person}{Bart Baesens}.}
  \bibinfo{year}{2017}\natexlab{}.
\newblock \showarticletitle{{GOTCHA!} Network-Based Fraud Detection for Social
  Security Fraud}.
\newblock \bibinfo{journal}{\emph{Management Science}} \bibinfo{volume}{63},
  \bibinfo{number}{9} (\bibinfo{year}{2017}), \bibinfo{pages}{3090--3110}.
\newblock
\href{https://doi.org/10.1287/mnsc.2016.2489}{doi:\nolinkurl{10.1287/mnsc.2016.2489}}


\bibitem[Virtanen et~al\mbox{.}(2020)]%
        {virtanen2020scipy}
\bibfield{author}{\bibinfo{person}{Pauli Virtanen} {et~al\mbox{.}}}
  \bibinfo{year}{2020}\natexlab{}.
\newblock \showarticletitle{{SciPy 1.0: Fundamental Algorithms for Scientific
  Computing in Python}}.
\newblock \bibinfo{journal}{\emph{Nature Methods}}  \bibinfo{volume}{17}
  (\bibinfo{year}{2020}), \bibinfo{pages}{261--272}.
\newblock
\href{https://doi.org/10.1038/s41592-019-0686-2}{doi:\nolinkurl{10.1038/s41592-019-0686-2}}


\bibitem[Von~Stackelberg et~al\mbox{.}(1953)]%
        {von1953theory}
\bibfield{author}{\bibinfo{person}{Heinrich Von~Stackelberg},
  \bibinfo{person}{Alan~T Peacock}, \bibinfo{person}{Erich Schneider}, {and}
  \bibinfo{person}{TW Hutchison}.} \bibinfo{year}{1953}\natexlab{}.
\newblock \showarticletitle{The theory of the market economy.}
\newblock \bibinfo{journal}{\emph{Economica}} \bibinfo{volume}{20},
  \bibinfo{number}{80} (\bibinfo{year}{1953}), \bibinfo{pages}{384}.
\newblock


\bibitem[Wang and Shroff(2017)]%
        {wang2017nonadditive}
\bibfield{author}{\bibinfo{person}{Sinong Wang} {and} \bibinfo{person}{Ness
  Shroff}.} \bibinfo{year}{2017}\natexlab{}.
\newblock \showarticletitle{{Security Game with Non-additive Utilities and
  Multiple Attacker Resources}}.
\newblock \bibinfo{journal}{\emph{Proceedings of the ACM on Measurement and
  Analysis of Computing Systems}}  \bibinfo{volume}{1} (\bibinfo{year}{2017}).
\newblock
\href{https://doi.org/10.1145/3084450}{doi:\nolinkurl{10.1145/3084450}}


\bibitem[Yang et~al\mbox{.}(2026)]%
        {yang2026patrol}
\bibfield{author}{\bibinfo{person}{Hao-Tsung Yang}, \bibinfo{person}{Ting-Kai
  Weng}, \bibinfo{person}{Ting-Yu Chang}, \bibinfo{person}{Kin~Sum Liu},
  \bibinfo{person}{Shan Lin}, \bibinfo{person}{Jie Gao}, {and}
  \bibinfo{person}{Shih-Yu Tsai}.} \bibinfo{year}{2026}\natexlab{}.
\newblock \showarticletitle{Patrol security game: Defending against adversary
  with freedom in attack timing, location, and duration}.
\newblock \bibinfo{journal}{\emph{ACM Transactions on Cyber-Physical Systems}}
  \bibinfo{volume}{10}, \bibinfo{number}{2} (\bibinfo{year}{2026}),
  \bibinfo{pages}{1--26}.
\newblock


\end{thebibliography}
\end{document}